\documentclass[a4paper,fleqn]{cas-dc}
\usepackage[numbers]{natbib}
\usepackage{breakcites}
\usepackage[utf8]{inputenc}
\usepackage{caption}

\usepackage{graphicx}
\usepackage{booktabs}
\usepackage{enumitem}
\usepackage{multirow}
\usepackage{xcolor}
\usepackage{amsmath,amssymb}
\usepackage{url}
\usepackage{listings}
\usepackage{anyfontsize}
\DeclareUnicodeCharacter{2032}{\ensuremath{'}}% prime in publisher BibTeX (e.g., FSE′14)

\lstdefinelanguage{diff}{
  morecomment=[f][\color{green!55!black}]{+},
  morecomment=[f][\color{red!65!black}]{-},
  morecomment=[f][\color{blue!65!black}]{@@},
}

\newcommand{\covPone}{88.3\%}
\newcommand{\covPtwo}{91.2\%}
\newcommand{\covPthree}{59.1\%}
\newcommand{\covPfour}{88.3\%}
\newcommand{\covPfive}{82.1\%}
\newcommand{\covPsix}{48.5\%}
\newcommand{\covPseven}{62.8\%}
\newcommand{\covPeight}{52.6\%}
\newcommand{\branchPone}{82.4\%}
\newcommand{\branchPtwo}{85.7\%}
\newcommand{\branchPfour}{87.0\%}
\newcommand{\branchPfive}{74.9\%}
\newcommand{\branchPsix}{60.5\%}
\newcommand{\branchPseven}{46.1\%}
\newcommand{\branchPeight}{50.3\%}
\newcommand{\statefieldPsix}{68.5\%}

\newcommand{\negativePthree}{19.0\%}
\newcommand{\outputPone}{45.9\%}
\newcommand{\casesPone}{7{,}694}
\newcommand{\casesPtwo}{7{,}085}
\newcommand{\casesPthree}{821}
\newcommand{\casesPfour}{369}
\newcommand{\casesPfive}{3{,}865}
\newcommand{\casesPsix}{110}
\newcommand{\casesPseven}{318}
\newcommand{\casesPeight}{270}
\newcommand{\strongPtwo}{68.3\%}
\newcommand{\weakPtwo}{30.1\%}
\newcommand{\strongPthree}{90.4\%}
\newcommand{\weakPthree}{9.3\%}

\newcommand{\weakPsix}{24.7\%}

\newcommand{\mutPtwo}{88.9\%}
\newcommand{\mutPthree}{96.2\%}
\newcommand{\mutPfour}{60.9\%}
\newcommand{\mutPfive}{81.0\%}
\newcommand{\mutPsix}{85.7\%}
\newcommand{\gateCommon}{70\%}

\newcommand{\mutantsPtwo}{910}
\newcommand{\killedPtwo}{809}

\newcommand{\mutantsPfour}{1{,}146}
\newcommand{\killedPfour}{697}
\newcommand{\survivedPfour}{447}
\newcommand{\mutantsPfive}{2{,}314}
\newcommand{\killedPfive}{1{,}869}

\begin{document}
\let\WriteBookmarks\relax
\def\floatpagepagefraction{1}
\def\textpagefraction{.001}

\graphicspath{{./images/}{./figs/}}

\shorttitle{Do AI-Generated Tests Verify Anything?}
\shortauthors{G. Pinto}

\title [mode = title]{Do AI-Generated Tests Verify Anything?}

\author[1]{Gustavo Pinto}[]
\cormark[1]
\ead{gpinto@ufpa.br}

\address[1]{Federal University of Par\'a, Bel\'em, Par\'a, Brazil}

\cortext[cor1]{Corresponding author}

\begin{abstract}
AI coding agents now write a large share of the tests that guard production code,
yet most of those tests are checked only for coverage, which rewards executing
lines rather than verifying behavior. Across eight agent-assisted industrial
repositories, we measure twenty verification metrics and find that tests
which look thorough often verify little: up to 30\% of assertions check only
that a value is present, files with full line coverage kill zero mutants, and
one project's mutation score sits below its own threshold. Coverage therefore
certifies execution, not verification, and a harness that trusts it will accept
tests that prove nothing. Replacing the coverage requirement with mutation
testing, and checking the assertion strength, mock scope, and order dependence
that coverage ignores, is the direct fix---one that would stop teams from
shipping tests that are green but hollow.
\end{abstract}

\begin{keywords}
AI-generated tests \sep
mutation testing \sep
verification \sep
test coverage \sep
software testing \sep
LLM coding agents
\end{keywords}

\maketitle

% ============================================================================
\section{Introduction}

AI coding agents now write a substantial share of the tests in production
repositories. A green build is treated as evidence of correctness, and coverage
is treated as evidence of thoroughness. But a test can be green while verifying
nothing: it can mock away the interesting behavior, assert the value the code
trivially produces, or be skipped. The central question of this paper is
\emph{do AI-generated tests verify anything?}---and, if not, what should the
harness that drives the agent do about it.

This question matters because the agent optimizes for whatever the harness
rewards. If the harness rewards coverage, the agent produces tests that touch
every line with mocks and \texttt{assert True}. If the harness rewards green,
the agent produces tests that pass by weakening themselves. The harness is the
steering mechanism, and most harnesses steer toward execution, not
verification.

We study eight internal repositories from a large payments company
that are actively developed with AI-agent assistance (each ships
\texttt{CLAUDE.md} and/or \texttt{AGENTS.md}, and uses agentic tools such as
Claude Code or Cursor, allowed by a company-internal LLM gateway). Code
creation with AI agents is strongly encouraged across the company, so these
repositories reflect ordinary, day-to-day agentic development rather than a
curated pilot. The projects
span three
languages, two orders of magnitude of test size, and a wide range of
AI-assistance intensity (from 0 to 465 AI co-author trailers per repo).\footnote{A
trailer is a structured key--value line at the end of a commit message, in this
case \texttt{Co-Authored-By: Name <email>}, which Claude Code and similar coding
agents append to record that they (co-)authored a change.} A trailer count is
therefore a per-repo \emph{lower bound} on how much of the code was written by an
agent: developers must opt in to emit the trailer, so any count is an
\emph{underestimate}---the true agent involvement is at least that high, and
likely higher.
This makes the corpus a natural laboratory for asking what AI-assisted testing
actually verifies and how to improve the verification loop.

Across these repositories we measure twenty test-quality metrics, organized
by the research question they answer, and observe a consistent verification gap
at each level---assertion strength, what the tests exercise, and stability. Most
tests assert a concrete value, but a substantial minority---\weakPtwo\ in one
Python project---assert only that a value is present, which line coverage counts
as covered while catching nothing. Only a small fraction of tests inspect a field
of the result they exercise (7--14\% in Python, \statefieldPsix\ in Kotlin), and
property-based testing is absent in all eight projects. Two projects expose
order-dependent tests that pass only under a favorable execution order. Branch
coverage runs everywhere below line coverage, by up to seven points. Coverage and
mutation testing, the two dominant quality signals, disagree precisely where the
tests are hollow: in one given project, files with full line coverage and zero
killed mutants are common, meaning the suite executes every line of a file while
no test in it can detect a single fault. The through-line is that the agent
writes whatever the harness rewards, and a harness
that rewards coverage or green gets tests that execute code without verifying it.

Our contributions are:
\begin{enumerate}[leftmargin=2em]
\item A corpus-level characterization of eight agent-assisted repositories across
language, size, test volume, coverage, mutation-testing configuration, and
team/AI-assistance intensity (Section~\ref{sec:corpus}).
\item A field observation that mutation testing, the strongest available
verification signal, is a hard gate in only four of eight projects, and that a
full mutation run costs about an order of magnitude more than the scoped run
those gates tolerate (Section~\ref{sec:mutation-runtime}).
\item A set of concrete mechanisms for making agent harnesses verify rather
than merely execute, grounded in the signals a harness already computes---
assertion strength, mock scope, and order dependence---with predictive mutation
testing as the path to making the strongest of them affordable
(Section~\ref{sec:lessons}).
\end{enumerate}

% ============================================================================
\section{Background}
\label{sec:background}

We distinguish two families of testing signals. \emph{Execution} signals ask
whether the code ran; \emph{verification} signals ask whether a wrong output
would fail the suite. The distinction is the paper's backbone, so we fix
terminology in the two subsections below.

\subsection{Execution signals}
\label{sec:background-execution}

\emph{Coverage} is the canonical execution signal. \emph{Line coverage} measures
the fraction of statements executed by the suite; \emph{branch coverage}
measures the fraction of control-flow branches taken. Neither checks that the
output is inspected: a suite can reach 100\% coverage while asserting nothing.
Coverage is cheap and universal, which is why it is the default requirement in most
harnesses---and why it is the signal an agent learns to satisfy.

\emph{Test execution health} is a second execution signal: whether the suite
runs green, how many tests pass versus fail, and whether that result is stable
across runs. It reports the state of the build, which (as we show) does not
imply verification.

\subsection{Verification signals}
\label{sec:background-verification}

\emph{Assertion quality} is the first verification signal. A test's value is
bounded by its oracle: the more of the output it inspects, the more wrong
outputs it can catch. We decompose assertion quality along several axes used in
the literature. \emph{Assertion strength} classifies a test by its strongest
assert---whether it checks a specific value, only a value's presence
(truthiness, non-null, non-empty), a mock call, a tautology, or nothing.
\emph{State-field coverage}~\cite{molina2025statefield} refines this by asking
how much of an object's \emph{state} the assertion inspects (a field, or just
that the object exists). \emph{Output-vs-side-effect} asks whether the assertion
compares the return value of the code under test, or merely that a call was
made. \emph{Edge-case} and \emph{boundary-value} coverage ask whether the test
exercises empty, null, zero, and off-by-one inputs---the classic boundary-value
analysis~\cite{jhanglani2026beyond}. \emph{Negative testing} (also called
\emph{exception testing}) asks whether the test exercises failure paths
(expected exceptions) or only the happy path.
\emph{Property-based testing} replaces hand-written examples with generators
that search the input space for counterexamples to an invariant.

\emph{Test stability} is a further verification signal: a test whose outcome
depends on execution order or wall-clock time does not verify a fixed behavior,
but an artifact of the environment. Order-dependent tests and flaky-prone tests
are two ways this instability manifests.

\emph{Mocking} is the dominant isolation technique and a second-order
verification risk. Mocking external or infrastructure dependencies is legitimate
isolation; mocking the project's own business logic can replace the very
behavior the test should verify (the ``mirror test''). The verification risk
therefore depends on \emph{what} is mocked, more than on whether a mock is
present.

\emph{Mutation testing} is the strongest available verification signal: it seeds
small faults (mutants) into the program and checks whether the tests can
\emph{kill} them by failing. The kill decision is operational, made by the
mutation tool: the tool applies a mutant to the
source, runs the tests that cover the mutated line, and inspects the exit code
of the test run. Exit code zero means the tests still pass and the mutant
\emph{survived}; exit code one means at least one test failed and the mutant was
\emph{killed}; any other non-zero exit code (collection error, import error,
internal error) means the run did not produce a verdict and the mutant is
excluded from the score. A surviving mutant is therefore a direct,
machine-checkable counterexample to the claim that a test verifies the code it
covers. The mutation \emph{score} is the fraction of killed mutants over killed
plus survived. Because a mutant is a concrete wrong output, mutation
subsumes---and can validate---the static assertion-quality signals above: a test
that inspects little state, avoids boundaries, or mocks its own logic should kill
few mutants. Mutation's cost, and the predictive-mutation remedies for it, are
discussed with our runtime data in Section~\ref{sec:mutation-runtime}.

% ============================================================================
\section{Method}
\label{sec:method}

\subsection{Research questions}
\label{sec:rqs}

We pose three research questions, each chosen to inform the design of a better
verification harness. We deliberately keep the set small: these are the
questions whose answers change what a harness should do.

\begin{description}[leftmargin=2em]
\item[\textbf{\emph{RQ1: Do AI-generated tests verify anything?}}] What share assert a
specific value versus only a value's presence, mock a call, or assert nothing;
how much of an object's state, of the input boundary, and of the failure path do
they exercise; and do they use property-based generators rather than hand-written
examples? Does high coverage coexist with hollow tests?
\item[\textbf{\emph{RQ2: Do coverage and mutation mislead?}}] Where line or
branch coverage is high, is the mutation score also high? Do line and branch
coverage diverge exactly where tests are hollow?
\item[\textbf{\emph{RQ3: Does the agent weaken tests to make them pass?}}] Do
commit histories show tests being skipped, asserts relaxed, or tests deleted,
rather than code being fixed?
\end{description}

RQ1 and RQ2 ask whether the two dominant quality signals---coverage and
mutation---actually measure what the harness needs. RQ3 asks whether the agent
games the requirement.

\subsection{Corpus}
\label{sec:corpus}

We analyze eight internal repositories (anonymized \textbf{P1}--\textbf{P8}; see
Table~\ref{tab:projects}). The per-project agent-usage evidence is described
alongside each project below.

\subsection{Project selection}
\label{sec:selection}

The candidate pool began with the internal repositories to which we had access
and that ship an agent manual. We applied three \emph{inclusion} criteria, which
keep the corpus both \emph{agent-assisted} and \emph{analyzable}---the paper's
core claims depend on measured coverage and mutation, not on static inspection
alone, so a project must be buildable and its tests runnable.

\begin{enumerate}[leftmargin=2em]
\item \textbf{Agent evidence.} The repository shows direct evidence of AI-agent
usage: an agent operating manual (\texttt{CLAUDE.md} or \texttt{AGENTS.md})
committed to the repository, optionally alongside a Claude Code project directory
(\texttt{.claude/}). We treat the manual as the primary signal and the co-author
trailer as a secondary intensity signal; the per-project evidence is described
alongside each project below.
\item \textbf{Runnable test suite.} The unit suite must build and pass locally,
or fail only for a documented environmental reason (an absent schema fixture, a
missing external service). A project whose tests cannot compile is excluded.
\item \textbf{Resolvable dependencies.} Third-party and internal dependencies
must resolve from the analysis environment. Projects whose private modules are
inaccessible to the analyst (either missing credentials or missing
\emph{permission} on a subgroup) are excluded, because coverage and mutation
cannot be computed without building.
\end{enumerate}

Eight of the candidates satisfy all three criteria and form the corpus. Two
others were screened and \emph{excluded}: one upstream open-source project was
excluded for having little local development (its agent activity is negligible);
and a Go project was excluded because one of its internal libraries lives in a
GitLab subgroup to which the analyst has no access, so the module could not be
fetched and the build could not complete (criterion~3). These cases illustrate
the practical boundary of the study: a project is in the corpus only if its
verification signals can actually be \emph{measured}.

\begin{table*}[htbp]
\centering
\scriptsize
\setlength{\tabcolsep}{3pt}
\resizebox{\textwidth}{!}{\begin{tabular}{@{}l l r r r r r r l r r l@{}}
\toprule
\textbf{Proj.} & \textbf{Lang} & \textbf{Src LOC} & \textbf{Test LOC} & \textbf{Test ratio} & \textbf{Test files} & \textbf{Test cases} & \textbf{First commit} & \textbf{Commits} & \textbf{Committers} & \textbf{Activity} \\
\midrule
P1 & Py/TS & 79{,}444 & 125{,}816 & 1.58 & 604 & \casesPone & 2026-07-08 & 1{,}287 & 8 & \includegraphics[height=2.8mm]{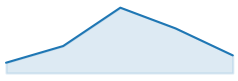} \\
P2 & Py/TS & 95{,}980 & 103{,}658 & 1.08 & 502 & \casesPtwo & 2026-02-25 & 666 & 9 & \includegraphics[height=2.8mm]{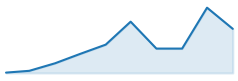} \\
P3 & Go & 23{,}183 & 13{,}287 & 0.57 & 152 & \casesPthree & 2026-04-02 & 180 & 14 & \includegraphics[height=2.8mm]{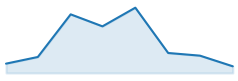} \\
P4 & Py & 3{,}942 & 2{,}772 & 0.70 & 33 & \casesPfour & 2026-04-14 & 177 & 15 & \includegraphics[height=2.8mm]{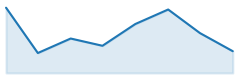} \\
P5 & Py & 40{,}665 & 53{,}964 & 1.33 & 276 & \casesPfive & 2025-09-05 & 1{,}044 & 21 & \includegraphics[height=2.8mm]{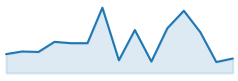} \\
P6 & Kotlin & 1{,}625 & 1{,}807 & 1.11 & 18 & \casesPsix & 2025-11-18 & 156 & 18 & \includegraphics[height=2.8mm]{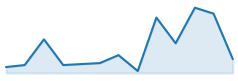} \\
P7 & Py & 3{,}233 & 1{,}297 & 0.40 & 35 & \casesPseven & 2026-05-25 & 401 & 2 & \includegraphics[height=2.8mm]{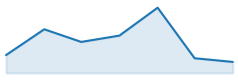} \\
P8 & Kotlin & 1{,}990 & 299 & 0.15 & 38 & \casesPeight & 2026-07-13 & 601 & 6 & \includegraphics[height=2.8mm]{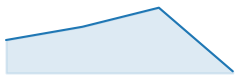} \\
\bottomrule
\end{tabular}}
\caption{Corpus overview. Source LOC excludes dependencies; test LOC counts
only test code; cases are static approximations (see Limitations); committers
counts distinct e-mails (overestimating true team size). Coverage is measured
locally where the suite could run; $\dagger$ = P2 unit subset only;
$\ddagger$ = P3 unit coverage over the 51 packages that carry tests (a naive
\texttt{go test ./internal/...} dilutes this to 8.9\% by counting untested
packages at 0\%); its \texttt{database} layer (13\%) is the integration-only
part that could not run for lack of the schema fixture. The ``Activity'' column
shows monthly commit volume over the project lifetime as a sparkline (area
chart).}
\label{tab:projects}
\end{table*}

The suites allocate verification effort across levels differently. P1 co-locates
unit and integration tests in a single monolithic directory (its DB-backed
\texttt{conftest.py} makes most ``unit'' tests hit a real database); P2 separates
\texttt{unit/}, \texttt{domain/}, \texttt{integration/}, and \texttt{e2e/} (413
unit files vs.\ 88 integration); P3 follows Go's idiomatic layout (126 unit
packages, with integration marked by a build tag); P4 keeps ``real''/``contract''
tests that hit live services apart from pure unit tests; P5 uses module
sub-directories (257 unit vs.\ 10 integration); P6 splits
\texttt{test/} from \texttt{intTests/} (13 vs.\ 10); P7 separates the
\texttt{eval/} tests that call a real LLM (5, marked \texttt{live}) from its 327
unit tests; and P8 is a Kotlin modular monolith whose 270 unit tests all run
green.

We next describe each project individually. They span three languages (Python,
Go, Kotlin), two orders of magnitude of source size, and the full range of
agent-assistance intensity; each paragraph below states the project's domain,
stack, team shape, and the agent-usage evidence that qualified it for the
corpus.

\paragraph*{P1 (journey platform)}\hspace{1em} Python (FastAPI) multi-step customer-journey
platform with LLM-driven decision paths. PostgreSQL 16 (SQLAlchemy/asyncpg),
Flyway, Kafka, Datadog. One dominant author (77\% of 1{,}287 commits over
4.2 months), 465 AI co-author trailers---the most AI-saturated project. Its
agent infrastructure is minimal: a local settings file and
\texttt{CLAUDE.md}+\texttt{AGENTS.md} manuals, with no hooks or commands, so its
agent usage is attested chiefly by the trailers.

\paragraph*{P2 (support backend)}\hspace{1em} Python (FastAPI/Granian) customer-support
backend with PostgreSQL and Redis. Most evenly distributed team (top author
28\% of 666 commits), lowest AI signature (8 trailers). Highest measured
coverage (\covPtwo), yet two tests failed locally in non-behavioral seams. Its
agent directory carries hooks, rules, and settings alongside
\texttt{CLAUDE.md}+\texttt{AGENTS.md}.

\paragraph*{P3 (cash-flow API)}\hspace{1em} Go GraphQL service (Echo + gqlgen) over
PostgreSQL, with BDD (Ginkgo) and Testcontainers. Single dominant author (73\%
of 180 commits), \emph{zero} AI trailers. Unit tests compile and pass
(\texttt{go test}); integration tests need a separate schema fixture and could
not run (see Limitations). Its coverage is bimodal: the \texttt{business}
(89.5\%) and \texttt{core} (85.0\%) layers are well covered, while the
\texttt{database} layer (13.0\%)---the part that depends on private modules and
whose tests do not run here---drags the project average to \covPthree. Despite
zero trailers, its \texttt{.claude/} directory is the richest of the corpus:
agents, commands, skills, and hooks.

\paragraph*{P4 (MCP server)}\hspace{1em} Lightweight Python MCP server (FastMCP/Starlette),
stateless, no DB. Small distributed team (top author 23\%), 62 AI trailers.
Green suite (375 passed) at 88.3\% coverage. Its agent directory carries
commands and skills only.

\paragraph*{P5 (multi-agent platform)}\hspace{1em} Largest AI codebase: Python (FastAPI)
LangGraph multi-agent system over PostgreSQL (TimescaleDB), Redis, Kafka.
Longest-lived and most distributed (1{,}044 commits over 14.5 months, 21
authors, top 17\%). 4{,}206 unit tests, \covPfive\ coverage, plus an LLM-as-judge
\texttt{evals/} harness. Its agent infrastructure is the most complete: agents,
commands, scripts, skills, and hooks, alongside
\texttt{CLAUDE.md}+\texttt{AGENTS.md}.

\paragraph*{P6 (segmentation API)}\hspace{1em} Kotlin (Spring Boot 3) read-side CQRS over
DynamoDB. Smallest codebase (1{,}625 LOC). Custom mutation runner (18
hand-curated mutants). Unit tests build and run on the host; integration tests
need a DynamoDB/LocalStack instance (see Limitations). Its agent directory is a
local settings file and a \texttt{CLAUDE.md} manual only.

\paragraph*{P7 (ONA agent API)}\hspace{1em} Python (FastAPI) HTTP API for a LangGraph
multi-agent assistant over PostgreSQL (pgvector, LangChain). 401 commits over
5.5 months by two authors, 144 AI co-author trailers. Its unit suite runs green
(327 passed) except five \texttt{eval/live} tests that require a real LLM token.
Unlike the other projects it ships only an \texttt{AGENTS.md} manual---no
\texttt{.claude/} directory and no \texttt{CLAUDE.md}---so it is included as a
boundary case that tests the inclusion criterion (see Limitations).

\paragraph*{P8 (payroll-loan API)}\hspace{1em} Kotlin (Spring Boot) modular monolith
for a payroll-deduction loan product, using kotest (DescribeSpec/StringSpec) and
MockK. 601 commits over 2.5 months, dominated by a single author (97\% of
commits) with only 9 AI co-author trailers---the weakest AI signature of the
corpus. Its unit suite (270 tests) builds and runs on JDK~25.

\subsection{Data collection}
\label{sec:collection}

\paragraph*{Data sources}\hspace{1em} We draw from three sources, all of which are
\emph{public to the repository} (no private or personal information is used).
First, the \emph{local repository}: the source code and test code, from which we
compute LOC, test counts, and the verification-strength, edge-case, and
flakiness classifications by parsing the files themselves. Second, the
\emph{version-control history} (commits, authors, and the
\texttt{Co-Authored-By} trailers), from which we compute team size, velocity,
lifetime, and the per-commit weakening classification. Third, the \emph{CI
configuration and pipelines} on GitLab, from which we read the mutation-testing
setup (tool, operator set, scope, threshold) and the job statuses and durations
that we report in Section~\ref{sec:mutation-runtime}. We also read the
\emph{agent-context files} that are committed to the repositories
(\texttt{CLAUDE.md}, \texttt{AGENTS.md}, and the \texttt{.claude/} directory)
to establish the inclusion criterion, because they are declarative project
configuration rather than conversation records.

For each project we then collect: (i) LOC of source and test (excluding
dependencies); (ii) test-file and test-case counts; (iii) line and branch
coverage; (iv) mutation-testing tool, operator set, scope, threshold, and CI job
status/duration; (v) team size, commit velocity, lifetime, and AI co-author
trailers; and (vi) a per-commit classification of test-touching changes into
skip/xfail, assertion-related, test-deletion, fix-test, and weaken/relax. In
total, the classifiers inspect 20{,}532 test cases; the mutation runs generate
4{,}524 mutants (P2 910, P3 133, P4 1{,}146, P5 2{,}314, P6 21); and the
order-dependence check re-runs seven suites in shuffled order 21 times (3 rounds
each).

\emph{What we do not analyze.} We do \emph{not} read or analyze any Claude Code
\emph{session} transcripts, per-session memory files, or prompt/response
conversation logs; we do not access any private user information, credentials,
or runtime telemetry. Every signal we report derives from code, version history,
and CI configuration that are already committed to the repositories, or from
public GitLab pipeline metadata.

\subsection{Analysis}
\label{sec:analysis}

\paragraph*{Tooling}\hspace{1em} We use off-the-shelf tools where they exist rather
than re-implementing them: \texttt{cloc} for line-of-code counts, the language
toolchains (Go's \texttt{go/ast}, Python's \texttt{ast}, and the tree-sitter
Kotlin grammar) for parsing, and the projects' own test and mutation runners
(\texttt{pytest}, \texttt{pytest-gremlins}, \texttt{go test}, Gradle/JaCoCo) for
execution-level results.

\paragraph*{Automated vs.\ manual}\hspace{1em} We compute the static metrics with
deterministic scripts (parsers and git queries) and make them fully reproducible;
we produce the dynamic metrics (coverage, mutation scores, CI durations) by
running the suites and commit them as CSVs. One step is deliberately manual and
qualitative: the RQ3 verdict on whether a commit \emph{weakens} a test. We first
use a keyword classifier to surface candidate commits, then read each candidate's
diff and assign a verdict (legitimate refactor, cost decision, deferral, or
genuine weakening), because a script can classify a commit message but cannot
judge whether removing a test alongside dead code is a weakening or a cleanup.
We save all data as CSVs and make all automated analyses reproducible through
scripts provided as artifacts (Section~\ref{sec:data}).

\paragraph*{Assertion-strength dimension}\hspace{1em} To measure whether a test
verifies behavior or merely passes, we classify each test function by its
\emph{strongest} assertion into five levels:
\begin{enumerate}[leftmargin=2.2em, itemsep=0.05em, topsep=0.1em]
\item \textbf{Strong} --- checks a specific value, comparison, or raised exception
(\texttt{assert f(2)==4}, \texttt{pytest.raises}, \texttt{assertEquals}).
\item \textbf{Weak} --- checks only \emph{presence}: truthiness, \texttt{is None},
\texttt{len>0}, \texttt{== []}, \texttt{== ""}, \texttt{== 0}, \texttt{== True}.
\item \textbf{Mock-only} --- checks only that a mock was called
(\texttt{mock.assert\_called\_once}), never a real return value.
\item \textbf{Trivial} --- a tautology (\texttt{assert True}, \texttt{assert x == x}).
\item \textbf{Assertion-free} --- executes code but asserts nothing.
\end{enumerate}

We implement the classifier as a syntax-tree analysis over each language's
native grammar. For Python we walk a test function's abstract syntax tree and
inspect its \texttt{ast.Assert} nodes, classifying an assertion by its
comparison operator: an equality or ordering comparison against a concrete value
is \emph{strong}, whereas a truthiness, membership, or identity check is
\emph{weak}. For Go we parse test files with the standard library's
\texttt{go/ast} and classify the Gomega matcher of each Ginkgo \texttt{It} block
by the same principle---a matcher that compares against a concrete value is
strong, one that checks only emptiness or nil is weak. For Kotlin we locate test
functions with the tree-sitter-kotlin grammar (a real
parser)\footnote{tree-sitter-kotlin grammar: \url{https://github.com/tree-sitter-grammars/tree-sitter-kotlin}.}
and classify their assertions analogously: comparing an actual against an
expected value is strong, and checking only non-null or a boolean truth value is
weak.

\paragraph*{Verification dimension}\hspace{1em} Assertion strength is necessary
but not sufficient to characterize whether a test verifies behavior. We
therefore measure six further dimensions, each chosen as a cheap \emph{static
proxy} for a dynamic signal that mutation testing makes explicit. Following
Jhanglani et al.~\cite{jhanglani2026beyond} (assertion strength, edge-case
coverage, flakiness potential) and Molina et al.~\cite{molina2025statefield}
(state-field coverage), we extend our classifier with:
\begin{enumerate}[leftmargin=2.2em, itemsep=0.05em, topsep=0.1em]
\item \textbf{Edge-case coverage} --- whether a test exercises an
empty/null/zero/boundary input (\texttt{None}, \texttt{[]}, \texttt{""},
\texttt{== 0}, \texttt{len()}, negative constants).
\item \textbf{State-field coverage} --- whether an assertion inspects a field of
the result (\texttt{assert r.x == v}) rather than only the object's presence.
\item \textbf{Boundary-value} --- whether an assertion involves an
empty/zero/off-by-one literal (\texttt{len(x)-1}, \texttt{x[0]}, \texttt{== 0}).
\item \textbf{Negative testing} (exception testing) --- whether a test expects a
failure (\texttt{pytest.raises}, \texttt{assertThrows}).
\item \textbf{Output-vs-side-effect} --- whether an assertion compares the return
value of a call or merely that a call was made.
\item \textbf{Property-based testing} --- whether a test uses a generator framework
(\texttt{hypothesis}/\texttt{@given} in Python, \texttt{gopter}/\texttt{testing/quick}
in Go, \texttt{forAll}/\texttt{checkAll} in Kotlin). None of the eight projects
used any of these frameworks or the example-free style they enable.
\end{enumerate}

All six dimensions follow a single specification,
implemented once per language against that language's real parser. Algorithm~1
states the shared rule; the three implementations differ only in how they obtain
the parse tree and in the idiom of the assertion call.

\begin{center}
\fcolorbox{gray!50}{gray!8}{%
\begin{minipage}{\columnwidth}
\vspace{0.3em}
\small\textbf{Algorithm 1} \enspace Static verification dimensions
(one test function)\\[0.3em]
\hrule\vspace{0.3em}
\small\textbf{Input:} the AST of one test function.\\[0.2em]
\small\textbf{for each} assertion $a$ with subject $s$ and compared literal
$v$:
\begin{enumerate}[leftmargin=1.8em, itemsep=0.05em, topsep=0.1em]
\item $v$ is an empty/null/zero/boundary input
(\texttt{None}, \texttt{[]}, \texttt{""}, \texttt{== 0}) \;\;$\Rightarrow$\;\;
\textbf{edge-case}
\item $s$ is a field access $x.y$ \;\;$\Rightarrow$\;\; \textbf{state-field}
\item $v$ is an empty/zero/off-by-one literal, or $s$ is
$\mathit{len}(x){\pm}1$ / $x[0]$ / $x[-1]$ \;\;$\Rightarrow$\;\; \textbf{boundary}
\item $a$ expects a failure (\texttt{raises}/\texttt{throws})
\;\;$\Rightarrow$\;\; \textbf{negative}
\item $s$ is the return value of a call $f(\cdot)$
\;\;$\Rightarrow$\;\; \textbf{output-vs-side-effect}
\item $a$ uses a property-based generator \;\;$\Rightarrow$\;\;
\textbf{property-based}
\end{enumerate}
\vspace{0.2em}
\end{minipage}}
\end{center}

The three implementations are structurally equivalent: Python walks
\texttt{ast.Assert} and \texttt{ast.Compare} nodes; Go inspects Ginkgo
\texttt{Expect(\ldots).To(matcher)} chains against Gomega matchers; Kotlin
inspects \texttt{call\_expression} / \texttt{infix\_expression} /
\texttt{navigation\_expression} nodes from tree-sitter-kotlin. Because the
assertion \emph{idiom} differs per framework (e.g., Kotlin's
\texttt{assertEquals(expected, actual)} splits a comparison that Python expresses
as a single \texttt{assert actual == expected}), the implementations are
equivalent at the level of the specification above, not line-by-line; we return
to this as a validity threat in Section~\ref{sec:limitations}.

\paragraph*{Test-stability dimension}\hspace{1em} We measure two facets of whether a
green result is stable. First, a static \emph{flakiness-potential} flag, following
Jhanglani et al.~\cite{jhanglani2026beyond}: a test
is flaky-prone if it depends on wall-clock time (\texttt{sleep},
\texttt{datetime.now}), randomness (\texttt{random.*}, \texttt{uuid}), or
non-deterministic I/O. Second, a direct \emph{order-dependence} check, following
the idea of Lam et al.'s
iDFlakies~\cite{lam2019idflakies}---a test that passes in one execution order but
fails in another is order-dependent (OD), a dominant source of flakiness---but
we re-implement the idea with each language's native reordering mechanism rather
than reusing iDFlakies' Java/Maven tooling, since iDFlakies is Java-specific and
our corpus spans Python, Go, and Kotlin. For Python we run the suite with
\texttt{pytest-randomly} (which shuffles test order) for three rounds and mark a
test OD if it passes in at least one round and fails in another; a test that
fails in every round is a deterministic failure, not flaky. For Go we use the
native \texttt{go test -shuffle=on}. For Kotlin (JUnit 5) we enable random
method and class ordering via \texttt{junit-platform.properties}
(\texttt{MethodOrderer\$Random} and \texttt{ClassOrderer\$Random}). We report the
number of OD tests and deterministic failures per project
(Table~\ref{tab:overview}).

% ============================================================================
\section{Results}
\label{sec:results}

We organize the signals by the research question each one answers. \textbf{RQ1}
(do the tests verify anything?) is answered by three families of signals:
\emph{assertion strength} (does a test assert anything meaningful?),
\emph{verification dimensions} (what behavior does the test exercise?), and
\emph{test stability} (is a green result trustworthy?). \textbf{RQ2} (do coverage
and mutation mislead?) is answered by the execution-level signals that close the
table: \emph{line} coverage, \emph{branch} coverage, and \emph{mutation} score.
\textbf{RQ3} (does the agent weaken tests?) is answered not by a column here but
by the commit-level analysis of Section~\ref{sec:results-rq3}.
Table~\ref{tab:overview} reports the RQ1 and RQ2 signals in a single view.

\begin{table*}[htbp]
\centering
\footnotesize
\setlength{\tabcolsep}{2pt}
\resizebox{\textwidth}{!}{\begin{tabular}{@{}l l r r r | r r r | r r r r r | r r@{}}
\toprule
 & & \multicolumn{3}{c}{\textbf{Coverage \& mutation}} & \multicolumn{3}{c}{\textbf{Assertion strength}} & \multicolumn{5}{c}{\textbf{Verification dimensions}} & \multicolumn{2}{c}{\textbf{Stability}} \\
\cmidrule(lr){3-5} \cmidrule(lr){6-8} \cmidrule(lr){9-13} \cmidrule(lr){14-15}
\textbf{Proj.} & \textbf{Lang} & \textbf{Line} & \textbf{Branch} & \textbf{Mut.} & \textbf{Strong} & \textbf{Weak} & \textbf{No-assert} & \textbf{Edge} & \textbf{State-f.} & \textbf{Boundary} & \textbf{Negative} & \textbf{Output} & \textbf{Flaky} & \textbf{OD} \\
\midrule
P1 & Python & \covPone & \branchPone & --- & 77.7\% & 20.9\% & 1.3\% & 80.0\% & 9.7\% & 42.0\% & 6.1\% & 45.9\% & 3.0\% & ---$^\dagger$ \\
P2 & Python & \covPtwo & \branchPtwo & \mutPtwo & 68.3\% & 30.1\% & 1.7\% & 89.1\% & 10.8\% & 47.0\% & 2.3\% & 45.0\% & 2.0\% & 4 \\
P3 & Go & \covPthree & --- & \mutPthree$^\ddagger$ & 90.4\% & 9.3\% & 0.3\% & --- & 32.2\% & 19.6\% & 19.0\% & 15.9\% & --- & 0 \\
P4 & Python & \covPfour & \branchPfour & \mutPfour & 76.5\% & 15.5\% & 8.0\% & 67.8\% & 7.4\% & 22.6\% & 5.0\% & 40.9\% & 0.3\% & 0 \\
P5 & Python & \covPfive & \branchPfive & \mutPfive & 74.5\% & 24.2\% & 0.6\% & 95.5\% & 14.3\% & 41.6\% & 4.1\% & 41.3\% & 3.2\% & 2 \\
P6 & Kotlin & \covPsix & \branchPsix & \mutPsix$^\S$ & 75.3\% & 24.7\% & 0.0\% & --- & 68.5\% & 33.7\% & 5.6\% & 50.6\% & --- & 0 \\
P7 & Python & \covPseven & \branchPseven & --- & 97.2\% & 2.4\% & 0.4\% & 96.4\% & 20.2\% & 22.9\% & 8.7\% & 32.8\% & 4.7\% & 0 \\
P8 & Kotlin & \covPeight & \branchPeight & --- & 100.0\% & 0.0\% & 0.0\% & --- & 62.2\% & 0.8\% & 19.5\% & 85.3\% & --- & 0 \\
\bottomrule
\end{tabular}}
\caption{All measured signals, per project. \emph{Coverage \& mutation} opens the
table with line/branch coverage and the mutation score. \emph{Assertion strength}
classifies each test by its strongest assert (strong/weak/no-assert); mock-only
and trivial assertions are omitted because they are essentially empty (0--0.7\%).
\emph{Verification dimensions} measure what behavior the test exercises:
edge-case, state-field, boundary, negative, and output. \emph{Test stability}
reports the static flaky-prone fraction and the order-dependent (OD) tests found
by shuffling. A dash marks a signal not measured for that project (Go/Kotlin have
no edge-case/flaky classifier). The mutation dashes (P1, P7, P8) are explained in
Table~\ref{tab:localmut}. $\ddagger$ = P3 over its \texttt{business} layer only;
$\S$ = P6 over the 14 of its 21 catalog mutants that applied; $\dagger$ = P1's
order-dependence run was not collected.}
\label{tab:overview}
\end{table*}

\subsection{RQ1: Do AI-generated tests verify anything?}
\label{sec:results-rq1}

\paragraph*{Assertion strength}\hspace{1em} we classify every test function by its
\emph{strongest} assertion into five levels: \emph{strong} (asserts a specific
value, comparison, or exception), \emph{weak} (asserts only presence: truthiness,
\texttt{is None}, \texttt{len>0}, \texttt{== []}, \texttt{== 0}), \emph{mock-only}
(asserts only that a mock was called), \emph{trivial} (\texttt{assert True} and
tautologies), and \emph{assertion-free} (no assertion at all). Note the
distinction between \emph{weak} and \emph{assertion-free}: a weak assertion
\emph{does} verify something---that a value exists or is non-empty---but it does
not verify the \emph{value}, so it cannot catch a wrong-but-present result. The
picture is far less uniform than coverage suggests: 68--78\% of Python tests are
strong, but a substantial 15--30\% are weak. P2 is the weakest Python project
(\strongPtwo\ strong, \weakPtwo\ weak); P6 (Kotlin) has the largest weak fraction
relative to its size (\weakPsix\ weak); and P3 (Go) is the strongest
(\strongPthree\ strong, \weakPthree\ weak). The weak fraction is invisible to
coverage: a weak assertion still \emph{executes} the line, so it contributes to
coverage while contributing little to verification. Listing~\ref{lst:weak} shows
a representative \emph{weak} test from P5: it asserts only that the result
\emph{is None} or \emph{is not None}, which cannot distinguish a correct result
from a wrong-but-present one. Listing~\ref{lst:strong} contrasts it with a
\emph{strong} test from the same file, which asserts a specific value that would
fail if the composition logic were wrong.

\begin{lstlisting}[caption={A weak assertion from P5: the test verifies only
presence (None), not a specific value.}, label={lst:weak}]
# P5 (excerpt)
def test_simulation_runs_without_error():
    out = run_simulation(...)
    assert out.error is None              # weak: only "no error"
    assert out.assurance_offer is not None # weak: only "offer exists"
\end{lstlisting}

\begin{lstlisting}[caption={A strong assertion from P5: the test checks specific
values, so a wrong result would fail.}, label={lst:strong}]
# P5 (excerpt)
assert await _run(last_msgs=[_msg(S1, "user", "text", 70)],
                  trigger="inbound", now=NOW) == S1   # strong: specific value
\end{lstlisting}

Our assertion-strength numbers are directly comparable to those of Jhanglani et
al.~\cite{jhanglani2026beyond}, who report that human-authored tests carry
88.1\% strong assertions versus 85.4\% for agent-generated ones. Our corpus
sits lower (68--78\% strong for the Python projects), but the comparison is not
apples-to-apples: their ``strong'' category is close to our \emph{strong +
weak} combined (since they count presence-checks as strong), whereas we
separate weak into its own class to expose the verification gap that coverage
hides. Reconciling on that basis, our projects are in line with---and P2, P5
slightly below---the agent-generated baseline they report, which is consistent
with our corpus being agent-assisted. We treat this as external validation that
the static classifier is measuring a real, comparable quantity, while noting
that the exact boundary between ``strong'' and ``weak'' is a taxonomy choice
that must be documented per study.

Across the Python projects
there are over a thousand mock-call assertions (\texttt{assert\_called\_once},
\texttt{assert\_not\_called}, \texttt{assert\_any\_call}), yet no test is
\emph{mock-only}: a test that asserts a mock was called almost always also
asserts a real value, as in \texttt{assert calls["error.type"] == "ValueError"}
alongside \texttt{span.set\_tag.assert\_called\_once\_with(...)}. The mock assert
is therefore \emph{complementary} to the value assert, not a substitute for it,
so the agents (and the developers) do not write tests that verify only a mock.
Because mock-only is essentially empty, we ask a sharper question: when a test
\emph{does} mock, what does it replace? We classify every
\texttt{patch}/\texttt{mocker.patch} target into three levels of verification
risk (Table~\ref{tab:mockscope}): \emph{external} (a third-party or I/O
dependency, e.g., \texttt{httpx}, Redis, the LLM client), \emph{infra} (the
project's own config, logging, or storage plumbing), and \emph{logic} (the
project's own business-logic module). Mocking \emph{external} or \emph{infra}
is legitimate isolation; mocking \emph{logic} is suspicious, because it can
replace the very behavior the test should verify. The share of \emph{logic}
mocks is substantial---38\% in P2, 56\% in P5, and 74\% in P1---so the empty
mock-only category does not mean the suites are free of mock-related weakness;
it means the weakness sits in \emph{what is mocked} rather than in
\emph{asserting on the mock}. This is the mirror-test risk that the simple
``mock-only'' label misses.

\begin{table*}[htbp]
\centering
\small
\setlength{\tabcolsep}{5pt}
\begin{tabular}{@{}l r r r r@{}}
\toprule
\textbf{Proj.} & \textbf{Patch targets} & \textbf{External} & \textbf{Infra} & \textbf{Logic} \\
\midrule
P1 & 242 & 12\% & 15\% & 74\% \\
P2 & 456 & 11\% & 51\% & 38\% \\
P4 & 2 & 0\% & 0\% & 100\% \\
P5 & 199 & 23\% & 22\% & 56\% \\
\bottomrule
\end{tabular}
\caption{What tests mock, by verification risk. \emph{External} = third-party or
I/O dependency; \emph{infra} = the project's own config/logging/storage;
\emph{logic} = the project's own business-logic module (suspicious, mirror-test
risk). The classifier is Python-only, so P3 (Go), P6, and P8 (Kotlin) are
omitted, as is P7, whose unit tests use no \texttt{patch}-style mocks. P4 has few
patch targets so its 100\% is not meaningful.}
\label{tab:mockscope}
\end{table*}

Listing~\ref{lst:mockmirror} shows the \emph{mock-mirror} pattern from P2: the
test configures a mock to be the class under test and then asserts that the
result \emph{is} the mock's return value---a tautology that passes even if the
real wiring is wrong.

\begin{lstlisting}[caption={A mock-mirror assertion from P2: the test verifies
the mock's return value, not real behavior.}, label={lst:mockmirror}]
# P2 (excerpt)
with patch("...InactivityService") as mock_svc_cls:
    result = inactivity_di.build_inactivity_service(scheduler, redis_client)
    assert result is mock_svc_cls.return_value   # verifies the mock, not the wiring
    assert kwargs["action_scheduler"] is scheduler
\end{lstlisting}

\paragraph*{Verification dimensions}\hspace{1em} Beyond assertion strength, we measure
what behavior each test actually exercises. \emph{Edge-case} coverage is high
across the Python projects (68--96\% of tests touch an empty/null/zero/boundary
input), so agent-assisted tests are not systematically happy-path only.
\emph{Boundary-value} is the most exercised dimension in Python (42--47\%) but
markedly lower in Go (19.6\%) and Kotlin (33.7\%)---partly idiom (Ginkgo's
\texttt{Expect(\ldots).To(Equal(0))} expresses a boundary differently from a
Python \texttt{assert len(x)==0}), partly real. \emph{State-field} coverage
varies widely: high in Kotlin (\statefieldPsix), where
\texttt{assertEquals(42, result.size)} asserts a field of the result, but low in
Python (7--14\%), where most assertions target a whole return value or a boolean
condition. \emph{Negative} testing is low everywhere (2--\negativePthree),
consistent with a happy-path bias. \emph{Output-vs-side-effect} shows that
roughly half of the Python assertions check a call's return value (\outputPone\ in
P1), while Go (15.9\%) and Kotlin (50.6\%) diverge---again a mix of idiom and
substance.

\emph{Property-based testing is absent.} None of the eight projects uses a
property-based framework: across all classified tests we found a single
\texttt{hypothesis} import (P1) and zero uses of Go's
\texttt{testing/quick}/\texttt{gopter} or Kotlin's
\texttt{forAll}/\texttt{checkAll}. Tests are therefore written example-by-example
(\texttt{assert f(2)==4}) rather than as invariants over generated inputs, which
leaves the suites blind to any input outside the handful of hand-written
examples.

\paragraph*{Test stability}\hspace{1em} The last question is whether a green result
is \emph{stable}, which we measure two ways. The \emph{static} way flags tests
that depend on wall-clock time or randomness: this is low across the corpus
(0.3--4.7\%), and Listing~\ref{lst:flaky} shows a P5 example that computes expiry
timestamps from the real wall clock, so its outcome can drift across the hour
boundary. The \emph{dynamic} way re-runs the suite with shuffled order to catch
order-dependent tests. Four projects are clean (P4, P3, P6, P7: 0 order-dependent
tests); the other two are not---P5 has 2 in its skill-catalog cache loader, and
P2 has 4 across its lock and metrics machinery, on top of 2 deterministic
failures. Notably, the order-dependent tests found by shuffling are \emph{not}
the ones the static detector flagged: the static signal looks for wall-clock and
randomness, whereas these failures arise from \emph{shared state across tests}
(a lock held, a cache warmed, a singleton reused), which no textual pattern
reveals. A test that passes only when its peers run before it does not verify its
own behavior, but an artifact of execution order---and a harness that only
re-runs in the same order will never see it.

\begin{lstlisting}[caption={A flaky-prone test from P5: it depends on the real
wall clock, so it can drift.}, label={lst:flaky}]
# P5 (excerpt)
cached_data = {
    "expires_in_ms": int((datetime.now(UTC) + timedelta(hours=1)).timestamp() * 1000),
    "evaluated_at": datetime.now(UTC).isoformat(),
}
\end{lstlisting}

\emph{Are these tests good, and why do they look like this?} By several
measures they are better than the ``hollow AI test'' stereotype suggests: 68--100\%
of tests carry a strong assertion, essentially none asserts only on a mock or a
tautology, 68--96\% of the Python tests touch an edge-case input, and the
assertion-strength profile matches the agent-generated baseline reported for open
source~\cite{jhanglani2026beyond}. The gaps are specific, and each has a plausible
cause in how an agent writes a test. \emph{Weak assertions} are the cheapest
assertion that passes: when the expected value is not evident from the task, an
agent can always assert that a result exists, and LLM-written oracles tend to
encode what the code currently does rather than what it should
do~\cite{konstantinou2024oracles}. This is not simply a property of LLM-backed
code: P2 and P5, whose outputs are partly model-generated, have the largest weak
fractions (24--30\%), but P7, also an LLM agent API, has only 2.4\%.
\emph{Few negative tests} follow from the way tests are requested---``add tests for
X'' describes the feature, not its failure modes---and agrees with the finding that
error-handling code is the part of agentic pull requests most often left
untested~\cite{dipongkor2026coverage}. \emph{No property-based tests} reflects the
example-by-example style that dominates the human tests these models learn
from~\cite{ouedraogo2026smells}, not an inability: an agent asked for properties
can write them~\cite{maaz2025agenticpbt}. \emph{Mocks of business logic} are the
shortest path to a fast, deterministic green test, since patching the neighboring
module removes whatever made the test hard to set up. And \emph{order dependence}
arises because each test is written for the change at hand, without a view of the
state other tests leave behind. Where the tests can improve is therefore
concrete: asserting values taken from the specification rather than from the
current output, testing failure paths and thresholds explicitly, stating
invariants over generated inputs, and mocking only external dependencies. None of
these gaps is visible to line coverage.

\subsection{RQ2: Do coverage and mutation mislead?}
\label{sec:results-rq2}

\paragraph*{Test execution health}\hspace{1em} Whether the suite even \emph{runs
green} is a prerequisite for trusting its coverage and mutation numbers.
Table~\ref{tab:exec} reports the local execution results we could obtain. Three
of the six suites run fully green (P4, P5, and P6's unit suite), with a fourth
(P2) green except for two failures in non-behavioral seams (a circuit-breaker
probe and an SPA-index assertion). P1's suite is DB-backed; with a local
PostgreSQL and applied migrations it runs to completion in about 15 minutes but
does not go green---207 failures and 29 errors alongside 7{,}959
passes---consistent with a suite that is large and expensive rather than small
and trustworthy. P7's unit suite is green except for five \texttt{eval/live}
tests that require a real LLM token and error out, not because the code fails.
P3's unit packages pass, but its integration tests could not run locally because
the schema fixture is produced from a separate worker repository that was not
present. The practical reading is that ``green'' and ``high coverage'' do not
travel together: P2 and P1 have the highest coverage yet are the only Python
projects that did not run cleanly.

\begin{table*}[htbp]
\centering
\small
\setlength{\tabcolsep}{5pt}
\begin{tabular}{@{}l r r r l@{}}
\toprule
\textbf{Proj.} & \textbf{Total} & \textbf{Passed} & \textbf{Failed} & \textbf{Notes} \\
\midrule
P1 & 8{,}190 & 7{,}959 & 207 & not green (DB-backed); 29 errors \\
P2 & 6{,}941 & 6{,}939 & 2 & green except 2 non-behavioral seams \\
P3 & 38 & 38 & 0 & packages; integration blocked (schema) \\
P4 & 376 & 375 & 0 & green (1 skipped) \\
P5 & 4{,}207 & 4{,}206 & 0 & green (1 xfailed) \\
P6 & 110 & 107 & 3 & unit green; 3 integration tests need DynamoDB \\
P7 & 332 & 327 & 5 & green except 5 eval/live errors (LLM token) \\
P8 & 270 & 270 & 0 & green (JDK 25) \\
\bottomrule
\end{tabular}
\caption{Local test-execution results. P4, P5, P6, P7, and P8's unit suite run
green; P2 is green except two seam failures; P1 runs but does not go green (the
207 failures are the meaningful signal, not the raw pass fraction); P3's
integration tests were blocked by a missing schema fixture.}
\label{tab:exec}
\end{table*}

We first ask whether the two faces of coverage---line and branch---diverge.
Table~\ref{tab:branchcov} reports both where a branch-coverage tool exists for
the language. The gap is small but consistent and widens with suite size: P4
(line \covPfour\ vs.\ branch \branchPfour) and P1 (line \covPone\ vs.\
branch \branchPone) differ by 1.3 and 5.9 points, while P5---the largest
suite---differs by 7.2 points (line \covPfive\ vs.\ branch \branchPfive). P6
(Kotlin) is the only project whose branch coverage (\branchPsix) \emph{exceeds}
its line coverage (\covPsix). This is not a contradiction but a difference of
denominators: JaCoCo's line coverage divides by \emph{every} executable line,
whereas branch coverage divides only by the conditional edges
(\texttt{if}/\texttt{when}/\texttt{?:}/\texttt{\&\&}) that exist. Code with no
decisions---Spring configuration, repository adapters, DTO mappings---enters the
first denominator but not the second, so leaving it unexecuted lowers line
coverage while leaving branch coverage untouched. P6 is exactly this case: 736
executable lines against only 147 branches (about five lines per branch), with
its DynamoDB-backed integration tests not run (Section~\ref{sec:limitations}), so
the branch-free persistence layer stays uncovered while the decision logic,
exercised by the unit tests, is largely covered. The dominant
pattern is the signature of \emph{condition-heavy} code exercised without both
branches of a conditional being taken: a test that calls a function but never
exercises its \texttt{else} still counts toward line coverage but not toward
branch coverage. Line coverage therefore overstates verification exactly where
the code has decisions to make.

\begin{table*}[htbp]
\centering
\small
\setlength{\tabcolsep}{5pt}
\begin{tabular}{@{}l r r r@{}}
\toprule
\textbf{Proj.} & \textbf{Line} & \textbf{Branch} & \textbf{Gap} \\
\midrule
P1 & \covPone & \branchPone & 5.9pt \\
P2 & \covPtwo & \branchPtwo & 5.5pt \\
P4 & \covPfour & \branchPfour & 1.3pt \\
P5 & \covPfive & \branchPfive & 7.2pt \\
P6 & \covPsix & \branchPsix & $-12.0$pt \\
P7 & \covPseven & \branchPseven & 16.7pt \\
P8 & \covPeight & \branchPeight & 2.3pt \\
\bottomrule
\end{tabular}
\caption{Line vs.\ branch coverage (local runs). Branch coverage is everywhere
lower than line coverage except in P6 (Kotlin), where branch-free code left
unexecuted by the unit suite lowers the line denominator's coverage but does not
enter the branch denominator. P3 (Go) has no native branch coverage and is omitted.}
\label{tab:branchcov}
\end{table*}

Mutation is configured in six of eight projects, but it is a hard gate in only
four (P1, P3, P4, P5). The \emph{criterion} the GitLab CI enforces differs across
projects: the four Python projects require the raw mutation \emph{score} (MS),
with P1 using $\ge$75\% and P2/P4/P5 using $\ge$70\%; P3 instead requires
go-gremlins' \emph{efficacy} (killed over killed+lived) \emph{and}
\emph{mutant-coverage}, both $\ge$70\%; and P6's hand-built runner has no
threshold at all. A consistent finding across the corpus is that \emph{no Python
project customizes its mutation operators}: each uses the default operator set
of its tool.\footnote{The tools and their default operators: pytest-gremlins
\url{https://github.com/si618/pytest-gremlins} (arithmetic, boolean, boundary,
comparison, return); go-gremlins \url{https://github.com/go-gremlins/gremlins}
(arithmetic, conditionals-boundary, conditionals-negation, increment/decrement,
invert-assignments, invert-logical, invert-loop-control, invert-negatives,
remove-self-assignments); the P6 custom runner (a hand-written YAML catalog of
18 mutants).} All four Python projects use the pytest-gremlins default set
(arithmetic, boolean, boundary, comparison, return), P3 uses the go-gremlins
default, and P6 uses a hand-written catalog. Operator selection is therefore not
a differentiator here; the real variation is in \emph{scope}, \emph{gating}, and
the \emph{metric} the harness enforces. This is itself a methodological lesson: the
corpus does not need operator-uniformity to be comparable, because the projects
are not being compared to each other on raw mutation score---they are compared
to their \emph{own} configured requirement, and even that requirement is not the same quantity
across projects. Table~\ref{tab:mutation} summarizes.

\begin{table*}[htbp]
\centering
\footnotesize
\setlength{\tabcolsep}{4pt}
\begin{tabular}{@{}l l l l l@{}}
\toprule
\textbf{Proj.} & \textbf{Tool} & \textbf{Threshold} & \textbf{CI status} & \textbf{Operators} \\
\midrule
P1 & pytest-gremlins & MS $\ge$ 75\% & gated & default \\
P2 & pytest-gremlins & MS $\ge$ 70\% & manual & default \\
P3 & go-gremlins & eff./cov $\ge$ 70\% & gated & default \\
P4 & gremlins + mutmut & MS $\ge$ 70\% & gated & default \\
P5 & pytest-gremlins & MS $\ge$ 70\% & gated & default \\
P6 & custom runner & n/a & manual & bool/neg/rem/ret \\
\bottomrule
\end{tabular}
\caption{Mutation configuration and CI gating. P1, P3, P4, and P5 enforce
mutation as a merge gate; P2 and P6 run it only manually; P7 and P8 configure no
mutation tool.}
\label{tab:mutation}
\end{table*}

CI reports the score of a \emph{scoped} run, so to measure each suite against
its own requirement over the whole code base we attempted a full local mutation
run on every project, using the project's own tool and its default operators
(for P7, which configures no tool, we used \texttt{pytest-gremlins}, the tool of
the other Python projects). Table~\ref{tab:localmut} lists what each attempt
produced and the problems we hit. Five projects (P2, P3, P4, P5, P6) yielded a
score, each with a caveat; three (P1, P7, P8) did not. P1's
suite does not reach a green baseline locally (207 failures and 29 errors), and
mutation needs one---a mutant counts as killed only when it turns a passing run
into a failing one---so no run was possible; its CI job sidesteps this by
mutating against a curated test subset. P7's run started but produced no
verdict: \texttt{pytest-gremlins} generated 1{,}591 mutants and every one ended
in an error, although the unmutated suite itself runs green (327 passed). We
traced this to \texttt{pytest-gremlins}' coverage-guided test selection, which
fails on P7's import structure (\texttt{--import-mode=importlib} with a
\texttt{src}-layout), so the run produced no score rather than a misleading one.
P8 configures no mutation tool, so there was
nothing to run. Among the runs that did complete, P2 required excluding two
failing tests to obtain a green baseline; P3 required private Go modules resolved
over SSH and, because go-gremlins accepts no recursive package patterns, a
per-package script restricted to the 19 packages of its \texttt{business} layer,
with the timeout coefficient raised from CI's 2 to 20 so that slow packages
would not be reported as timeouts; and in P6, 7 of the 21 mutants in the
hand-written catalog no longer applied because their code snippets were stale,
leaving 14 scored mutants.

\begin{table*}[htbp]
\centering
\footnotesize
\setlength{\tabcolsep}{4pt}
\resizebox{\textwidth}{!}{\begin{tabular}{@{}l l l r r p{7.2cm}@{}}
\toprule
\textbf{Proj.} & \textbf{Tool} & \textbf{Scope of the local run} & \textbf{Mutants} & \textbf{Score} & \textbf{Problems encountered} \\
\midrule
P1 & pytest-gremlins & --- & --- & --- & Not run: the suite has no green baseline locally (207 failures, 29 errors). \\
P2 & pytest-gremlins & \texttt{src/domain}, \texttt{src/common} & \mutantsPtwo & \mutPtwo & Two failing tests excluded to obtain a green baseline. \\
P3 & go-gremlins & \texttt{business} layer (19 packages) & 133 & \mutPthree & Private modules over SSH; per-package runs (no recursive patterns); timeout coefficient 20; 5 mutants not covered. \\
P4 & pytest-gremlins & full \texttt{src} & \mutantsPfour & \mutPfour & None (1 timeout, 1 error); $\sim$35\,min. \\
P5 & pytest-gremlins & configured targets, \texttt{test/unit} & \mutantsPfive & \mutPfive & None (7 pardoned); $\sim$88\,min. \\
P6 & custom runner & \texttt{src/main/kotlin} (8 files) & 21 & \mutPsix & 7 catalog mutants failed to apply (stale snippets); score over 14. \\
P7 & pytest-gremlins & \texttt{src} & 1{,}591 & --- & Every mutant errored; no verdict produced. \\
P8 & --- & --- & --- & --- & Not run: no mutation tool configured. \\
\bottomrule
\end{tabular}}
\caption{Local mutation runs. Five projects (P2--P6) produced a score; three
(P1, P7, P8) did not. The score is killed over killed plus
survived; mutants that errored, timed out, or were pardoned are excluded.}
\label{tab:localmut}
\end{table*}

Where the runs completed, the results expose the gap between
configured and achieved verification. The full local run on P4 generated
\mutantsPfour\ mutants (comparison 175, boolean 389, return 396, arithmetic 58,
boundary 128), of which \killedPfour\ (\mutPfour) were killed and \survivedPfour\ (39.1\%) survived --
\emph{below the project's own 70\% requirement}, which the CI only passes by scoping
mutation to the changed files rather than the whole tree. The survival rate
varies sharply by operator (Table~\ref{tab:mutants}): \texttt{boundary}
mutants survive at 74\% and \texttt{boolean} at 41\%, whereas
\texttt{arithmetic} survives at only 10\%. This means the suite's weakness is
not uniform: it fails to distinguish small boundary and boolean changes, the
kinds of off-by-one and logic-inversion faults that matter most in practice.
This profile is what one would expect from tests written the way agents tend to
write them. A boundary mutant (\texttt{>=} turned into \texttt{>}) is killed only
by an input that sits exactly on the threshold, and an agent that derives its
examples from the implementation tends to pick typical values and assert whatever
the code returns for them---LLM-generated oracles mostly capture the program's
actual rather than its expected behavior~\cite{konstantinou2024oracles}. The
corpus is consistent with this reading: P4 has the lowest boundary-value rate of
the Python projects (22.6\% of tests), the highest assertion-free fraction
(8.0\%), and no property-based tests, and it is the project where boundary
mutants survive most (74.2\%); P2 and P5, whose tests exercise boundaries roughly
twice as often (47.0\% and 41.6\%), let only about a quarter of boundary mutants
survive (25.8\% and 25.7\%). Three projects cannot establish a correlation, and
we cannot attribute individual tests to the agent (Section~\ref{sec:limitations}),
but the pattern points to the same remedy as RQ1: a harness that asks for
threshold inputs, or for properties over generated inputs, targets exactly the
mutants these suites miss.
A committed mutation report from P2 (single file, 89 mutants) showed a 100\%
score, illustrating how much scope selection---not operator selection---drives
the reported number.

\begin{table*}[htbp]
\centering
\small
\begin{tabular}{@{}lrrrr@{}}
\toprule
\textbf{Operator} & \textbf{Total} & \textbf{Killed} & \textbf{Survived} & \textbf{Survival} \\
\midrule
boolean & 389 & 230 & 159 & 40.9\% \\
return & 396 & 276 & 120 & 30.3\% \\
comparison & 175 & 108 & 67 & 38.3\% \\
boundary & 128 & 33 & 95 & 74.2\% \\
arithmetic & 58 & 52 & 6 & 10.3\% \\
\midrule
Total & \mutantsPfour & \killedPfour & \survivedPfour & 39.1\% \\
\bottomrule
\end{tabular}
\caption{P4 mutation results by operator (full local run, 35\,min). The
mutation score is \mutPfour, below the project's \gateCommon\ threshold; boundary and boolean
operators are the weakest points.}
\label{tab:mutants}
\end{table*}

This is where coverage and mutation genuinely \emph{mislead together}.
Table~\ref{tab:covmut} lists P4 files whose line coverage is high yet whose
mutation score is zero or near-zero. The clearest cases are the Pydantic schema
modules---\texttt{schemas/collection.py} and \texttt{schemas/c360.py}---which are
fully covered (100\%) but kill no mutant: their tests instantiate the model and
check that no error is raised, so no test asserts the value of any field, and
the mutation run (which seeds a fault into a field) finds nothing that can
detect it. This is the concrete meaning of the research question: coverage
reports ``thorough,'' mutation reports ``no verification,'' and the two disagree
precisely where the tests are hollow. Coverage by itself would flag none of these
files as a problem.

\begin{table*}[htbp]
\centering
\small
\setlength{\tabcolsep}{6pt}
\begin{tabular}{@{}l r r r@{}}
\toprule
\textbf{File (P4)} & \textbf{Coverage} & \textbf{Killed} & \textbf{Mutation} \\
\midrule
\texttt{schemas/collection.py} & 100\% & 0/4 & 0\% \\
\texttt{schemas/c360.py} & 100\% & 0/1 & 0\% \\
\texttt{tools/n8n\_tools.py} & 78\% & 0/1 & 0\% \\
\texttt{clients/c360.py} & 62\% & 23/57 & 40\% \\
\texttt{clients/financial\_contract.py} & 44\% & 18/56 & 32\% \\
\texttt{observability/metrics.py} & 98\% & 4/16 & 25\% \\
\bottomrule
\end{tabular}
\caption{Where coverage and mutation disagree in P4. The Pydantic schema modules
(\texttt{schemas/*}) are fully covered yet kill no mutant: the tests instantiate
the model but never assert a field value. Files with genuinely low coverage
(\texttt{clients/n8n.py}, \texttt{clients/tiana.py} at 0\%) are omitted here
because their zero mutation score is explained by being untested, not by hollow
assertions.}
\label{tab:covmut}
\end{table*}

The picture is not uniform across projects. The full run on P5 (the
largest AI codebase) killed \killedPfive\ of \mutantsPfive\ mutants (\mutPfive), and
the run on P2 killed \killedPtwo\ of \mutantsPtwo\ (\mutPtwo), both \emph{above} their
70\% requirement; P3's \texttt{business} layer killed all 128 covered mutants
(\mutPthree), and P6's catalog yielded \mutPsix. The three projects without a
score are themselves a finding: the strongest verification signal could be
measured in only five of eight projects, and its absence was driven by a failing
baseline (P1), a missing tool (P8), or tool incompatibility (P7)---the adoption
barrier the paper addresses.

The per-operator
profile also differs from P4's: in P5, \texttt{boundary} survives at 25.7\%
(vs.\ 74.2\% in P4), \texttt{boolean} at 18.3\% (vs.\ 40.9\%), and no operator
exceeds a 26\% survival rate; P2's worst operator is \texttt{boundary} at 25.8\%.
P4's weakness is concentrated and severe (boundary and boolean), whereas P2's
and P5's are shallow and spread evenly. So agent-assisted projects can be
mutation-healthy or mutation-weak depending on maturity and scope: P5 ships an
LLM-as-judge \texttt{evals/} harness and enforces mutation in CI, whereas P4 (a
younger, smaller tool server) passes its CI gate only by scoping mutation to
changed files. The contrast suggests that mutation health is a function of the
harness, not of the mere presence of an agent---which is precisely the lever
this paper aims to pull.

\emph{How good are these suites?} Coverage and mutation disagree exactly where
the tests are weakest: several P4 files are fully covered yet kill no mutant
(100\% coverage, 0\% mutation). By mutation the suites are uneven rather than
uniformly hollow---P2, P3, and P5 clear their own requirement (\mutPtwo,
\mutPthree, \mutPfive) while P4's full-tree score (\mutPfour) falls below
it---so a suite's quality follows the gate that enforces it more than the agent
that wrote it.

\paragraph*{Mutation runtime and the cost of enforcing it}\hspace{1em}
\label{sec:mutation-runtime} Mutation is expensive, and the corpus shows it
concretely. A CI pipeline mutates only the files an MR touches---a \emph{scoped}
run---whereas our \emph{full} local runs were far slower, which is the cost gap
between what a requirement tolerates and what a full audit costs: P4's full-tree
run took $\sim$35 minutes, P5's took $\sim$88 minutes, and P3's \texttt{business}
layer alone took $\sim$20 minutes across its 19 packages. P6's hand-curated
21-mutant catalog is the exception---it completes in under two minutes because
the mutant space is fixed by hand rather than generated. The spread is the
concrete cost of mutation: a full run is one to two orders of magnitude slower
than the scoped requirement, which is why every project that gates on mutation
scopes it to the files a merge request touches. This is the adoption barrier
documented at Google~\cite{petrovic2021mutation}: the mutant space grows with
program size, and the runtime can exceed what a team will pay unless it is
scoped and enforced; the same study reports that developers exposed to mutants
write better tests over time, which we return to in Section~\ref{sec:future}.
Predictive mutation testing~\cite{zhang2016predictive,jain2023contextual,lu2026witness}
attacks the cost directly by predicting, without execution, which mutants will
survive.

\subsection{RQ3: Does the agent weaken tests to make them pass?}
\label{sec:results-rq3}

We operate under a working assumption, which we state and later flag as a
threat: \emph{the tests are written by the agent}. This is reasonable on three
grounds: the inclusion criterion (every repository is agent-assisted), the
commit messages we read (e.g., ``Add tests for X''), and our familiarity with
the teams and their development practices, where agent assistance is an
established part of the workflow. But the assumption is not individually
verifiable from the trailer, which is a lower bound. Under this assumption,
``weakening'' means the agent changed a test to make the suite pass.

We classified every test-touching commit into five signals
(Table~\ref{tab:weaken}):
\begin{itemize}
  \item \emph{skip/xfail}---the test is skipped or marked expected-failure;
  \item \emph{assert}---an assertion is added, relaxed, or removed;
  \item \emph{delete-test}---a test or its file is removed;
  \item \emph{fix-test}---the test itself is edited to correct it;
  \item \emph{weaken/relax}---the test is explicitly weakened to pass.
\end{itemize}
``Fix-test'' commits outnumber ``delete-test'' and ``weaken/relax'' by roughly
an order of magnitude, and the explicit ``weaken/relax'' signal is essentially
absent (0 across all projects).
Because the trailer-based authorship signal is known to be a lower bound, we do
\emph{not} attribute weakening to agent or human; instead we read the commits
themselves to ask the sharper question: is there \emph{explicit} evidence of
tests being weakened---skipped, relaxed, or deleted---to make the suite pass?

\begin{table*}[htbp]
\centering
\small
\begin{tabular}{@{}l r r r r r@{}}
\toprule
\textbf{Proj.} & \textbf{Test commits} & \textbf{skip/xfail} & \textbf{assert} & \textbf{delete} & \textbf{fix} \\
\midrule
P1 & 554 & 9 & 1 & 3 & 19 \\
P2 & 314 & 4 & 1 & 2 & 12 \\
P3 & 53 & 1 & 0 & 0 & 1 \\
P4 & 45 & 0 & 0 & 0 & 1 \\
P5 & 414 & 13 & 2 & 1 & 23 \\
P6 & 32 & 0 & 0 & 0 & 3 \\
\bottomrule
\end{tabular}
\caption{Test-touching commits classified by signal (skip/xfail, assert-related,
delete-test, fix-test). The explicit ``weaken/relax'' signal is 0 in all
projects.}
\label{tab:weaken}
\end{table*}

Of the 1{,}412 test-touching commits in Table~\ref{tab:weaken}, 34 carried a
weakening keyword (skip, disable, delete-test, and their Portuguese equivalents)
and touched a test file; we reviewed all 34 by hand. The verdict is that every
one of them is \emph{legitimate}, not weakening. ``Delete-test'' commits turn out to remove \emph{dead code together
with its tests}---e.g., P2's \texttt{d358f311} removes the entire
\texttt{ticket\_sync} feature, 23 files and 3{,}003 lines, tests included, because
the feature is gone, not because the tests failed; likewise P1 removed dead
webhook code alongside its tests, and P2 removed unused dev mocks with their
tests. The one skip with an explicit rationale (P5's \texttt{a1870725},
``Skipped kafka\_consumer\_manager, 300\,s timeout'') was a \emph{deferral}: the
test exists today (133 lines, no skip marker), so it was postponed for slowness,
not deleted to pass, and the one P6 ``delete'' was a revert of an
annotation, not a test weakened to pass.

So the answer to RQ3, on this corpus, is \emph{no}: we find no \emph{explicit}
evidence that the agent (or a developer) weakens tests to make them pass. The
weakening signals that do exist in the classified commits are concentrated in
infrastructure skip/xfail markers (the conditional no-ops of RQ1), and the
explicit ``delete/skip/disable'' commits are, on inspection, legitimate. This is
a \emph{negative result} that runs against the intuition that an agent would
weaken tests to make them pass, and it is the more
trustworthy for being read from the diffs rather than inferred from an
incomplete authorship trailer. We phrase it as ``no \emph{explicit} weakening''
deliberately: a subtle weakening---loosening an assertion or swapping a mock
without an obvious commit message---would not surface in a keyword search, so
our method can rule out the loud cases but not the silent ones; this residual
uncertainty is a threat we note in Section~\ref{sec:limitations}.

A related question is whether the tests change \emph{at all}, or are
write-once. They change a great deal, but almost always \emph{alongside} the
code they exercise: across the four Python projects, 83--96\% of commits that
touch a test file also touch a source file. The 168 test-only commits
(P1 70, P2 25, P4 2, P5 71) are overwhelmingly \emph{additive or corrective},
not weakening: 143 (85\%) add test code (a net-positive line change), 10 (6\%)
edit tests without shrinking them, and only 11 (7\%) remove test code, which
are the delete-test candidates shown in Table~\ref{tab:weaken} to be legitimate
cleanups of dead or orphaned tests. So the trajectory is: tests evolve with the
code, and when they move on their own it is to add or fix coverage, not to
reduce it.

We also ask whether skip/xfail markers \emph{accumulate} over time---a
progressive weakening would show as a steadily rising count. Tracking every
commit that changed a skip marker, two projects show a slow rise and the rest
stay flat. P1 grew from zero to ten skip markers across eight commits over four
months, all in infrastructure seams---tests that touch a database or broker and
skip themselves when that dependency is unavailable (e.g.,
\texttt{pytest.skip("Redis server not available")})---none reversing an
assertion.

\begin{lstlisting}[language=diff, caption={An infrastructure-seam skip in P5: a
circuit-breaker test skips when the external \texttt{pybreaker} library is not
installed, guarding the seam rather than reversing the assertion.},
label={lst:skip-seam}]
-assert cb.get_state_info()["state"] == "open"
+if cb.get_state_info().get("library") != "pybreaker":
+    pytest.skip("pybreaker is not installed")
+assert cb.get_state_info()["state"] == "open"
\end{lstlisting}

P5 grew from zero to fifteen, spread across three commits over nine
months, also in infrastructure. P4 added two and P7 none. The rise is therefore
modest and, importantly, concentrated in \emph{seams}, not in assertions: the
suites skip tests when a dependency is missing, and do not skip tests to hide a
failing assertion. P2 is the instructive case in the
opposite direction: a single merge commit (2026-07-01) added 383 skip markers,
every one with the explicit reason \texttt{TODO-REMOVE-ME-MERGE: failing
pre-existing or main-introduced bug}, and a later commit (2026-09-03) removed 366
of them---a transient merge artifact with a written rationale, not a slow
disabling of the suite. The markers therefore rise slowly where they rise at all,
and they guard seams rather than reverse assertions, which corroborates the
negative result: we find no evidence of progressive test weakening, only bounded,
explained skip markers that come and go with the features they guard.

\emph{Why is there no weakening?} The contrast with benchmark studies, where agents
do edit or delete tests~\cite{zhong2026impossiblebench}, is instructive. There,
the agent faces a pre-existing test it cannot satisfy; here, tests change together
with the code they exercise (83--96\% of test-touching commits in the Python
projects), are---under our working assumption---written by the same agent in the
same change, and reach the main branch through merge requests. An agent that writes the test alongside the code has no failing test to
weaken; it can simply write a weak one. Our results suggest that this is where the
weakness enters: the risk in these suites is not tests made weaker after the
fact, but tests that were weak when they were written (RQ1) and that a coverage
requirement accepts (RQ2). The improvement this points to is a review of the
\emph{strength} of newly added tests, not only of edits to existing ones.

% ============================================================================
\section{Implications for Verification Harnesses}
\label{sec:lessons}

The purpose of this study is to understand the quality of the tests in
agent-assisted repositories and, from that understanding, to suggest how the
harness---the loop of spec, implementation, test, and requirement that
determines what the agent optimizes for---might be improved. Each research
question carries one implication. From RQ1, a harness
that checks only coverage accepts weak assertions, happy-path bias,
example-only testing, and mocks of business logic, so it needs signals that see
them: assertion strength, mock scope, and stability under shuffled order. From
RQ2, coverage and mutation are not redundant---they disagree exactly where tests
are hollow (100\% coverage, 0\% mutation)---so the requirement must be mutation,
not coverage, and its cost (Section~\ref{sec:mutation-runtime}) is the obstacle the
harness must engineer around. From RQ3, the risk is not an agent gaming the
requirement but tests that are weak when written and a requirement that rewards
execution over verification, so the harness should judge new tests, not only
edits to old ones. We turn these into the following mechanisms.

\paragraph*{Make the requirement verify, not just execute}\hspace{1em}
Coverage rewards execution; mutation rewards verification. The four projects
that enforce mutation (P1, P3, P4, P5) are the only ones whose suites are audited
for verification power. Harnesses should make mutation a \emph{blocking} requirement,
not an optional report.

\paragraph*{Scope mutation to the hot path, and cap its cost}\hspace{1em}
A full mutation run took $\sim$35 minutes on P4 and $\sim$88 minutes on P5,
against 2--8 minutes for the scoped CI runs. The fix is scope and budget: mutate only the files an MR touched, run only when
those files changed, and set a time budget with fail-fast. Scoping has a blind
spot, though: P4 gates on mutation only over the files an MR touches, so hollow
tests committed earlier against unchanged files are never re-examined---scoped
gating must be paired with a way to revisit the files it leaves out.

\paragraph*{Detect test-weakening signals in the diff}\hspace{1em}
Lint every MR's diff for new skip/xfail markers, deleted test files, asserts
changed to weaker forms, and new mocks replacing a real seam with a canned
value. The classifier we provide as an artifact (Section~\ref{sec:data}) detects
these signals and can be enforced in CI.

\paragraph*{Seed property-based testing by default---but do not trust it blindly}\hspace{1em}
Our corpus found no property-based testing in any of the eight projects: every
test is a hand-written example. What would a harness gain by generating
properties by default? The benefit is bounded and conditional, not automatic.
Property-based testing is strongest exactly where example-based tests are
weakest---at \emph{boundaries}. A generator that draws from the full input domain
would have reached the off-by-one and empty-container cases that boundary
mutants exploit, which is the same weakness our mutation results expose (74\%
boundary-mutant survival in P4). In that sense a default property harness
attacks the same failure mode as mutation, but by widening the \emph{inputs}
rather than by seeding faults---and it is far cheaper than mutation, since it
runs in the same budget as the unit suite. The conditional is the oracle: a
property must assert an invariant (``the result is sorted'', ``output length
equals input length''), and a weak invariant is no better than a weak
assertion. An agent asked to produce properties could just as easily emit
\texttt{for all x: f(x) is not None}, which is a property in name only and would
fail to kill the same mutants that example tests already miss. Whether
generating properties by default helps therefore depends on the agent producing
\emph{non-trivial invariants}, and it may produce none. The honest answer is
that we do not know from this corpus---it is precisely the kind of question the
deferred feedback experiment (Section~\ref{sec:future}) should settle, by
measuring mutant-killing before and after a property-based harness is switched
on.

\paragraph*{Verify LLM-touching code with contracts, not only mocks}\hspace{1em}
A mock-based unit test verifies nothing about what the model says or decides.
Require a second layer: recorded contract tests, an LLM-as-judge harness (as P5
ships), and mutation targeted at the non-model logic (prompt assembly, retry,
fallback). Report coverage and mutation scores over LLM paths separately.

\paragraph*{Close the mutation loop with the agent}\hspace{1em}
As future work (Section~\ref{sec:future}) argues, extend the requirement into a
mechanism: generate mutants, present the surviving
ones to the agent as ``your tests missed these,'' and require it to write a
killing test or justify the survival. This turns mutation from a requirement into a
teacher---the feedback effect reported at Google~\cite{petrovic2021mutation}.

\paragraph*{Is mutation alone sufficient?}\hspace{1em}
If runtime were free, mutation would still not be a complete harness. First, it
measures whether a test can \emph{distinguish} a behavior change, not whether
that behavior is \emph{correct}; it must be paired with an oracle (spec,
contract, or LLM-as-judge). Second, it is only as strong as its operator set
and scope---all Python projects here use the default operator set and P1/P5
narrow the scope, so whole mutant classes are never generated. Third, it does
not reach the hardest code (LLM calls, external side effects). The runtime
barrier is addressable: predictive mutation testing
\cite{zhang2016predictive,jain2023contextual,lu2026witness} predicts mutant
outcomes without execution. \texttt{MutationBERT}~\cite{jain2023contextual}
encodes method, mutant, and test jointly and reports a lower misclassification
rate than prior work; \texttt{WITNESS}~\cite{lu2026witness} reaches comparable
accuracy with lightweight classical models. For a harness, these enable a
practical pipeline: run full mutation on changed files only, and use a
predictive model to pre-rank mutants, spending execution budget only where the
signal is uncertain. This keeps mutation's verification power while removing
the cost that forces today's gates to mutate only the changed files.

% ============================================================================
\section{Related Work}
\label{sec:related}

\paragraph*{Agent tests in the wild}\hspace{1em} The work closest to ours measures
the tests that coding agents produce. Agent-written tests raise coverage in only
a minority of PRs, with error-handling code the most
under-tested~\cite{dipongkor2026coverage}; a static study of over 200{,}000 test
files finds agents slightly behind humans on assertion strength and ahead on edge
cases~\cite{jhanglani2026beyond}. These studies are static or
coverage-based; ours adds runtime signals---mutation, branch coverage, and order
dependence---on industrial repositories. On the concern behind our RQ3,
controlled benchmarks show agents will edit or delete tests when passing requires
it~\cite{zhong2026impossiblebench}, and that validating only on changed tests can
mask incorrect patches~\cite{wang2026swebench}; our field result points the other
way, locating the risk not in tests weakened after the fact but in tests that
were weak from the start.

\paragraph*{The coverage yardstick}\hspace{1em} Whether a test is good is usually
reduced to whether it passes and raises coverage, and this is the criterion
behind most of the field's test generators, in research
benchmarks~\cite{schafer2023testpilot,liu2023evalplus} as much as in deployed
systems such as Meta's TestGen-LLM~\cite{alshahwan2024testgen}, IBM's
ASTER~\cite{pan2025aster}, and Uber's AutoCover~\cite{rastenis2026autocover}. The
evidence that the criterion is the problem rather than the solution comes from
the systems that stepped off it: benchmark tests had to be augmented with
mutation-based inputs before they caught real bugs~\cite{liu2023evalplus}, and a
mutation-guided generator reports that about half of the tests it keeps would be
rejected under a coverage-only bar~\cite{foster2025ach}. This is not a quirk of
generated tests: code can be \emph{pseudo-tested}---covered yet
unverified~\cite{veraperez2019pseudo}---whereas mutation score tracks real
faults~\cite{just2014mutants,papadakis2018mutation}. Our RQ2 measures this
divergence directly, on agent-assisted suites under the gates their teams
configured.

\paragraph*{What the tests verify}\hspace{1em} A second line asks whether LLM-written
tests check the right thing, independent of coverage. Their oracles mostly encode
what the program currently does rather than what it should~\cite{konstantinou2024oracles,molinelli2025oracles},
and the tests carry the smells of weak human tests~\cite{ouedraogo2026smells}; on
mocking, LLMs and developers make different choices~\cite{qin2025mock}, and what
is mocked matters more than whether it is~\cite{spadini2017mock}. Flakiness is a
further symptom of the same gap: generated tests for database systems are more
flaky than existing ones, with prompt-context flakiness carrying
over~\cite{berndt2026flaky}. Our assertion-strength, mock-scope, and stability
dimensions turn these qualitative findings into quantities a harness can
enforce.

\paragraph*{Closing the loop}\hspace{1em} Finally, our mechanism for making
verification affordable is prefigured but not yet used as a teacher. Surviving
mutants have been fed back to an LLM to obtain stronger
tests~\cite{dakhel2024mutap,foster2025ach}, and an agent asked for properties can
write Hypothesis tests that find real bugs~\cite{maaz2025agenticpbt}. None of the
repositories we studied closes this loop: mutation is a gate, never a teacher.

% ============================================================================
\section{Limitations}
\label{sec:limitations}

Not every suite ran end to end. P3's unit tests compiled and passed on the host
toolchain, but its integration tests need a schema fixture produced by a separate
worker repository that was not available; P6's unit tests run on the host, while
its integration tests need a DynamoDB/LocalStack instance. P1's DB-backed suite
runs to completion against a local PostgreSQL with migrations applied, but not
green (207 failures and 29 errors alongside 7{,}959 passes), so its coverage was
measured on a failing suite. P1's order-dependence run was likewise not
collected: its DB-backed suite does not run green, so the shuffled re-runs that
order-dependence detection requires would be confounded by the 207 pre-existing
failures and expensive to repeat. Where a run could not be obtained, the project
is marked ``n/a''.

Several counts are approximations. Committer counts use distinct e-mail
addresses and therefore overestimate team size (name and e-mail variants, release
bots), while co-author trailers undercount agent involvement, because only some
developers emit them. Test-case counts are a static lower bound, one per
declared test unit rather than per executed invocation: a \texttt{def test\_*}
in Python (including \texttt{async def}), a \texttt{func TestXxx} or a Ginkgo
\texttt{It}/\texttt{Entry} block in Go, and a \texttt{fun} or kotest
\texttt{it} block in Kotlin. A \texttt{@pytest.mark.parametrize} decorator, a Go
table-driven test, or a Kotlin \texttt{@ParameterizedTest} therefore counts once
even though it runs many cases, so parameterized and table-driven tests are
under-counted.

We validate the verification-strength classifier against hand-labeled examples
rather than a formal oracle, so the exact boundary between ``strong'' and
``weak'' is a taxonomy choice that shifts the reported fractions.

The five structural dimensions are implemented once per language against that
language's own parser, so the implementations are equivalent at the level of the
specification, not line by line. Assertion idioms differ by framework---Kotlin's
\texttt{assertEquals(expected, actual)} splits what Python writes as a single
\texttt{assert actual == expected}, and JUnit's \texttt{assertThrows<T>\{\ldots\}}
parses as a binary expression rather than a call---so cross-language numbers are
only approximately comparable, and we read the Python and Go/Kotlin columns
qualitatively rather than on a common scale. The detectors are also lower bounds:
an assertion matcher we did not enumerate counts as not exercising a dimension,
and the property-based result in particular covers only the common generator
frameworks (\texttt{hypothesis}, \texttt{gopter}, \texttt{testing/quick},
\texttt{forAll}/\texttt{checkAll}). These are static proxies: a boundary literal
in a test does not prove that the test would kill a boundary mutant.

Mutation scores are not uniformly comparable across projects. P2's run excluded
two broken tests that blocked mutation collection, P3's score covers only its
\texttt{business} layer, and P6's covers only the 14 catalog mutants that still applied, so only the
Python runs (P2, P4, P5), which share tool and operators, are comparable---and
even these differ in scope (P4 over its full \texttt{src}, P2 and P5 over their
configured targets). P1, P7, and P8 have no score at all (Table~\ref{tab:localmut}), and the claim that
coverage misleads rests on a small number of projects; it should be read as
illustrative until more projects are run. The feedback revalidation deferred to
future work is further blocked by the absence of mutation reports committed over
time: we found a single-file report in P2 only. Re-running the mutation analyses
against the current repository checkouts reproduces P4 (60.9\%) and P6 (85.7\%),
but not the others: P5's current code has fewer mutable spots (2{,}314 mutants
vs.\ the 6{,}766 measured at collection, at an 81.0\% score), and P2's run no
longer completes cleanly (its \texttt{src}-layout bridge leaves most mutants
erroring rather than killed or surviving). The scores are therefore the values
measured at collection time, on the repository states then current.

Finally, we report signals over each repository's entire test suite, not over
tests individually attributed to an agent. Because the co-author trailer is a
lower bound on agent involvement, we cannot say which test was written by an
agent and which by a human, only that a suite comes from an agent-assisted
repository; the title's ``AI-generated'' is shorthand for ``the tests of
agent-assisted repositories,'' and the findings characterize those suites rather
than make a per-test causal claim about authorship. The same assumption underlies
RQ3, where it is reasonable given the inclusion criterion and the commit messages,
but not individually verifiable. RQ3's search for weakening is also keyword-based
and reviewed by hand, so it rules out the loud cases (explicit
``skip/delete/disable'' commits) but not the silent ones (a loosened assertion or
a swapped mock with no telltale message); its negative result means ``no
\emph{explicit} weakening detected,'' not ``no weakening of any kind.''

% ============================================================================
\section{Conclusion}

We set out to answer whether the tests that AI agents write actually verify
anything. Across eight agent-assisted industrial repositories, the answer is
nuanced. On verification strength, most tests do assert a concrete value, but a
substantial fraction (15--30\% in Python, \weakPsix\ in Kotlin) are \emph{weak}:
they check that a value is present or non-empty, not what that value is, and
this weakness is invisible to line coverage---though, as we note, the fraction
is comparable to prior agent-generated baselines once taxonomies are reconciled,
so it is better read as a property of agent-assisted suites than as a stark
departure. On the relationship between the two dominant quality signals,
coverage and mutation testing disagree where it matters---in P4, files with full
line coverage and zero killed mutants are common, meaning that a suite can
execute every line of a file while no test in it can detect a single fault, and
that project sits below its own mutation gate while others sit above. And on the
fear that an agent weakens
tests to pass them, we found no evidence of it: the ``deleted'' tests are dead
code removed alongside its feature, and the one explicit skip was a deferral,
not a dodge.

The through-line is the harness. The agent writes whatever the harness rewards,
and a harness that rewards coverage or green will get tests that execute code
without verifying it. The cheapest corrective is to make \emph{mutation} the
gate, not an optional report; the obstacle is its cost, which the corpus shows
concretely (full runs of 35--88 minutes against scoped CI runs of a few minutes), and which predictive
mutation testing is positioned to remove. The tools we release---the
assertion-strength, mock-scope, and weakening classifiers---let a harness detect
the verification gap that coverage hides, and are the practical contribution
behind this study.

\subsection{Future Work}
\label{sec:future}

The most promising direction follows directly from the Google
finding~\cite{petrovic2021mutation} that developers exposed to mutants write
better tests---the more mutants they act on, the fewer survive over time. Our
corpus could revalidate this feedback loop, and extend it to the agent: does an
\emph{LLM} that writes tests improve when exposed to mutants, and do
LLM-\emph{generated} mutants teach as well as human-generated ones? This is
our deferred RQ4. Six of eight projects here already have the mutation machinery
in place, four of them as a merge gate; they only lack the feedback step, in which surviving mutants are
presented back to the agent as ``tests your suite failed to catch'' and the
agent is required to write a killing test or justify the survival. We found no
project currently doing this---mutation is used as a gate, never as a teacher.
A controlled experiment varying (human vs.\ LLM) $\times$ (human vs.\
LLM-generated mutant) would settle whether the verification gap we measure can
be closed by feeding mutants back to the agent that writes the tests.

% ============================================================================
\section*{Use of AI in this study}
\label{sec:ai-usage}

A large language model assisted this study in three ways: it helped
\emph{write and review the text}, \emph{write the analysis parsers} (the
Python, Go, and Kotlin test classifiers and the verification-dimension
detectors), and \emph{configure the execution environments} for the projects'
test suites and mutation runs. Every number we report is nonetheless produced
by deterministic scripts over the raw data, never by the model, and the model's
suggestions are always verified by running the scripts. The parsers are grounded
in each language's native syntax tree---Python's \texttt{ast}, Go's
\texttt{go/ast}, and a tree-sitter grammar for Kotlin---so their correctness
rests on the language grammar rather than on pattern matching; we compared them
against a regex baseline (which over-counted ``strong'' and under-counted
``weak'' tests) but did not validate them against an independent hand-labeled
oracle. This disclosure is itself a subject of the study: the paper is about
tests produced by coding agents, and the analysis was itself assisted by one.

% ============================================================================
\section*{Data Availability}
\label{sec:data}

The analysis scripts used in this study are available at
\url{https://github.com/placeholder/do-ai-generated-tests-verify} (placeholder URL,
to be finalized before publication). They parse test code with real
syntax-tree parsers (Python \texttt{ast}, Go \texttt{go/ast}, and the tree-sitter
Kotlin grammar) and compute the static metrics reported here (test counts,
assertion strength, verification dimensions, mock scope, flakiness potential,
and the test-commit and weakening signals) from any local checkout of a
repository; the repository also documents the commands used to obtain coverage,
mutation, and order-dependence results. The source code of the studied projects
is proprietary and is not released.

% ============================================================================
\section*{Conflict of Interest}
\label{sec:coi}

The authors declare no conflict of interest.

% ============================================================================
% References: refs.bib holds the publishers' own BibTeX entries; the
% bibliography is generated by BibTeX (numbered, in order of first citation).
\bibliographystyle{cas-model2-names}
\bibliography{refs}

\end{document}